# Scalability without scaling? Addressing scaling bottlenecks through architectural and relational responses in cyber-physical platform ecosystems[☆]

Shayala Yesmin[a,*], Marin Jovanovic[b], Pia Hautamäki[c], Paavo Ritala[a,d]

[a] *LUT Business School, Lappeenranta-Lahti University of Technology LUT, Yliopistonkatu 34, Lappeenranta, 53850, Finland*
[b] *Department of Operations Management, Copenhagen Business School, Solbjerg Plads 3, 2000 Frederiksberg, Denmark*
[c] *Unit of Industrial Engineering and Management, Faculty of Management and Business, Tampere University, Korkeakoulunkatu 7, 33720 Tampere, Finland*
[d] *Luleå University of Technology, Laboratorievägen 14, SE-971 87 Luleå, Sweden*

ABSTRACT

Industrial incumbents have invested heavily in digital platforms in the hope of improving the scalability of their offerings. Yet many platforms grow in technical capability without becoming easier to extend to the next customer, market, or partner. We examine how the orchestrators of such cyber-physical business-to-business (B2B) platform ecosystems address bottlenecks that impede the conversion of scalability into scaling. Drawing on a multiple-case study of five global industrial incumbents, we identify recurring bottlenecks at three loci: core entrenchment at the platform core, boundary rework at the customer boundary, and absorption shortfall in the ecosystem. At each locus, orchestrators pair an architectural response with a relational one. Architectural responses create arrangements designed for reuse, whereas relational responses secure the cooperation of a particular business unit, customer, or partner in using them. We then develop propositions on the mechanisms of scalability without scaling. As architecture resolves technical bottlenecks, the bottlenecks to further expansion migrate to relational components held by actors largely outside the orchestrator's authority. Interfaces, contracts, and partner programs can be reused in new settings, but each new customer and partner must still agree to use them, and cooperation spreads mainly through endorsement by those who already cooperate. The study contributes to research on organizational scaling, replication, and B2B platform governance by showing that a platform can be scalable without scaling, that replication carries a solution's technical side but not the cooperation needed to use it, and that dyadic governance is a condition of participation.

## 1. Introduction

The digitalization of industrial manufacturing has become one of the defining strategic challenges of the past decade (Kohtamäki et al., 2020; Kowalkowski et al., 2017). As products become commoditized, manufacturers increasingly turn to digital servitization, developing data-driven services based on their installed bases, engineering capabilities, and customer relationships (Kohtamäki et al., 2019). Yet broadening a service portfolio often raises coordination demands and delivery costs that erode the returns digital servitization is expected to generate (Benedettini et al., 2017; Cenamor et al., 2017; Gebauer et al., 2005).

Digital platforms appear to offer a way out, and industrial business-to-business (B2B) firms increasingly combine digital servitization and platformization as growth logics (Salonen et al., 2026). In platforms, a stable core of shared standards and interfaces lets the core and its modules be reused rather than rebuilt, and each additional participant raises the value of participation for others, creating a platform ecosystem (Springer et al., 2025). For industrial firms, platforms should thus turn customized service provision into configurations that can be reused and scaled across heterogeneous customers and markets (Cenamor et al., 2017; Jovanovic et al., 2022b).

In practice, high-profile cyber-physical platform ventures that integrate digital services with physical infrastructures and assets have stalled or been discontinued at launch or scaling stages despite substantial investment. Examples include Maersk's TradeLens, GE's Predix, and Vestas' Covento (Jovanovic et al., 2022a; Springer et al., 2025). These

[☆] This article is part of a Special issue entitled: ‘Servitization, Digitalization and Scalability’ published in Technological Forecasting & Social Change.

[*] Corresponding author.
*E-mail address:* Shayala.Yesmin@lut.fi (S. Yesmin).

outcomes rarely stem from a single cause. Research points to conflicting interests among ecosystem partners, limited complementor engagement, disputes over data governance, power asymmetries, and struggles over value appropriation (Randhawa and Springer, 2025; Van Dyck et al., 2024). Platform discontinuations are the most visible end of these dynamics.

A more subtle outcome of B2B platform challenges is when a platform keeps operating while its expansion stalls or plateaus. For example, global firms in transportation, automation, marine and energy systems, and heavy machinery have built platforms on top of large, increasingly digitized installed bases, with modular architectures and connected assets in the field (Cenamor et al., 2017; Filosa et al., 2025). Yet many of these platforms grow in technical capability without corresponding gains in reach, customer uptake, or recurring revenue (Randhawa and Springer, 2025; Van Dyck et al., 2024). The digital services built on them depend on close integration with customers and service partners, and that integration is difficult to scale (Salonen et al., 2026). A platform architecture may therefore meet the technical requirements for reuse and still not scale, a pattern we refer to as *scalability without scaling.*

Cyber-physical platform ecosystems are prone to this pattern because digital services (i.e., “cyber”) are layered onto heterogeneous installed equipment and assets (i.e., “physical”) that customers own and operate (Ritala and Jovanovic, 2024; Salonen et al., 2026; Springer et al., 2025). Neither modularity nor network effects guarantee diffusion where legacy equipment requires adaptation, operational data are restricted, or intermediaries prioritize other activities (Adner and Kapoor, 2010; Anderson et al., 2022). Following platform ecosystem research, we call these obstacles bottlenecks (Baldwin, 2015; Hannah and Eisenhardt, 2018). The platform orchestrator, the incumbent that builds and governs the platform, can resolve some of them architecturally, by building shared interfaces or data models that can be reused across settings (Jansen and Tippmann, 2026). Others, however, depend on the cooperation of a particular customer or partner, who holds the decision rights over the assets and data involved (Jacobides et al., 2024; Springer et al., 2025). Platform scaling is therefore a governance and coordination problem across interdependent actors that cannot typically be resolved with technology alone (Ritala and Jovanovic, 2024; Springer et al., 2025).

To explain why scalable platforms potentially stall, organizational scalability research offers a good starting point. It separates scalability, an organizational capability, from scaling, the process of expanding outputs (Coviello et al., 2024), and explains how resource, business model, and organizational conditions interact as firms grow (Bustinza et al., 2026; Jansen and Tippmann, 2026). Similarly, replication research shows how firms transfer validated routines and practices from the setting in which they were proven to new ones (Ringov et al., 2025; Winter and Szulanski, 2001). Together, these accounts locate the conversion of scalability into scaling largely within the scaling organization, in the coherence of its resources, structures, and validated routines and practices. However, because industrial platforms are meta-organizations, i.e., organizations of organizations (Springer et al., 2025), the conditions and work required for scaling are distributed across business units, customers, dealers, and complementors whose cooperation the orchestrator cannot fully control (Springer et al., 2025; Van Dyck et al., 2024). Scalability and replication research thus leave open how an orchestrator intervenes to unblock expansion when the cooperation on which expansion depends lies outside its authority. This leads us to the following research question:

*How do platform orchestrators in cyber-physical B2B ecosystems address bottlenecks that impede the conversion of scalability into scaling?*

We address this question through a qualitative multiple-case study of five global incumbents in capital-intensive industrial sectors. We draw on 21 semi-structured interviews with managers and experts responsible for digital services, platform architecture, commercialization, and ecosystem development, supported by secondary documents that we used to describe the cases. Comparing the cases allows us to separate recurring patterns from differences in platform maturity, architecture, and relational dependence (Eisenhardt, 1989; Eisenhardt and Graebner, 2007). We deliberately take the orchestrator's perspective: our data show how managers interpreted bottlenecks and developed responses to them, not how customers or partners perceived those bottlenecks.

Our analysis follows the three loci where platform research locates recurring scaling challenges: the platform core, the customer boundary, and the ecosystem. At the core, legacy systems and product-centric routines meant that the same development and integration work had to be repeated for each product line and market (*core entrenchment*). At the customer boundary, access to assets and data, technical compatibility, and contractual terms had to be settled anew in each customer environment (*boundary rework*). In the ecosystem, technically ready offerings met markets and partners that lacked the capabilities, incentives, or demand to take them up (*absorption shortfall*). At each locus, orchestrators paired an architectural response with a relational one: core reconfiguration with internal legitimation, interface translation with customer qualification, and channel enablement with partner commitment. The architectural responses created arrangements designed for reuse, whereas the relational responses secured a particular actor's cooperation in using them. Building on these findings, we develop propositions on the mechanisms of scalability without scaling. As architecture resolves technical bottlenecks, the bottlenecks to further expansion migrate to relational components held by others. Architecture makes the technical side of a complementarity generic, while alignment with each customer and partner remains specific. Boundary resources lower the cost of each agreement without replacing it, and cooperation spreads with less-than-proportional effort mainly through endorsement by participants who already cooperate.

Our study makes three contributions. First, we contribute to research on organizational scaling (Coviello et al., 2024; Jansen and Tippmann, 2026) by explaining how a platform can be “scalable without scaling”. Because architectural success shifts the bottleneck to decisions the orchestrator does not hold, the coherence that scalability requires can be achieved while scaling stalls. This also extends ecosystem bottleneck research, which shows that firms can target the components that constrain a system (Hannah and Eisenhardt, 2018). Second, we contribute to replication research (Ringov et al., 2025; Winter and Szulanski, 2001) by showing that when an autonomous party holds the receiving setting, the scaling template, understood as a working example of a practice that a firm reproduces in a new setting (Winter and Szulanski, 2001), splits into two different dimensions. Its technical side can be copied exactly, whereas its relational side must be rebuilt in each setting or carried there by those who already cooperate. Third, we contribute to research on B2B platform governance by showing that dyadic governance is a condition of participation rather than an exception to arm's-length governance (Huber et al., 2017). This holds because decision rights over the assets and data that participation requires are located mainly with customers and partners (Springer et al., 2025). This finding also further clarifies why combining servitization and platformization as growth logics is difficult (Salonen et al., 2026).

## 2. Theoretical background

### 2.1. Digital servitization and the conversion problem

Servitization, the transition from products to integrated combinations of products, services, and knowledge-based solutions (Raddats et al., 2019; Vandermerwe and Rada, 1988), has entered a digital phase built on smart product–service–software systems – *digital servitization* (Hsuan et al., 2021; Kohtamäki et al., 2019; Kowalkowski et al., 2021). Manufacturers pursue it to escape commoditization and to build service revenues on large installed bases (Kastalli and Van Looy, 2013; Oliva and Kallenberg, 2003). Yet manufacturers often struggle to realize the expected returns from servitization (Sun and Oliva, 2026). Early successes with committed lead customers often rely on customized, labor-intensive solutions (Jovanovic et al., 2019). Extending these services meets misaligned channels, limited willingness to pay, and competition from intermediaries or customers' own capabilities (Garcia Martin et al., 2025; Kowalkowski et al., 2025; Sun and Oliva, 2026). As portfolios broaden, coordination demands and delivery costs rise, producing the “service paradox”: substantial service investment that fails to yield the expected returns (Benedettini et al., 2017; Gebauer et al., 2005).

Digital platforms promise to resolve this problem by turning bespoke work into configurations that are reused rather than rebuilt, while participation by customers and complementors extends reach (Cenamor et al., 2017; Jovanovic et al., 2022b). At root, the promise concerns the economics of repetition: the second delivery of a digital service should cost less than the first, and the next customer less than the last (Bohan et al., 2024; Ringov et al., 2025). As such, digital platforms promise to scale a variety of solutions by creating coordination structures that cater to different incentives and needs of ecosystem participants (Ritala, 2024). Scaling in this sense is distinct from capability development. In B2B contexts, a platform can add features and connect more assets while each additional deployment still requires substantial engineering and coordination (Ritala and Jovanovic, 2024). The service paradox then reappears at the platform level, as digital investment adds operational friction instead of enabling scale-efficient growth (Cenamor et al., 2017; Kohtamäki et al., 2020).

Organizational scalability research further clarifies the core challenge of B2B platform scaling. Scalability is an organizational capability rooted in coherence among technological architecture, organizational architecture, and business model, whereas scaling is the process of expanding outputs without a proportional increase in inputs (Coviello et al., 2024). A technically reusable component therefore does not by itself make the organization that develops, sells, and supports it scalable. Resource, business model, and organizational scalability interact as firms grow (Bustinza et al., 2026; Jansen and Tippmann, 2026), and scaling falters when growth advances along one dimension while another constrains it (Jansen and Tippmann, 2026). Resource type matters too: software, codified data, and cloud-based assets can be replicated at near-zero marginal cost, whereas human expertise, managerial attention, and financial capital remain capacity-constrained (Giustiziero et al., 2023; Jansen and Tippmann, 2026). Replication research approaches the problem from another angle, explaining how firms transfer validated routines and practices across contexts (Ringov et al., 2025; Winter and Szulanski, 2001). These must be copied closely enough to keep working yet adapted to new settings, and their tacit elements are costly and error-prone to reproduce (Ringov et al., 2025). Replication research also largely assumes that the replicator can implement the template at the receiving site, whether through ownership or a franchise contract (Winter and Szulanski, 2001). A platform may thus be scalable by design and still not scale.

Overall, these literatures treat the conversion of scalability into scaling as work the scaling organization does itself: it aligns its resources, structures, and business model, replicates its validated routines and practices exactly, and adds capacity where scarce resources hold growth back.

### 2.2. Scalability and scaling in cyber-physical B2B platforms

Following Springer et al. (2025), we define B2B digital platforms as meta-organizational structures that form cyber-physical ecosystems, in which diverse firms combine and exchange physical and digital assets across multiple market sides to create and capture value. Industrial incumbents increasingly build such platforms to reconfigure legacy products and assets into digitally enabled service ecosystems (Den Hartigh et al., 2023; Ritala and Jovanovic, 2024). Platform theory attributes their scalability mainly to two mechanisms. Modular architecture, a stable core of shared standards and interfaces surrounded by peripheral modules, allows the core and its modules to be reused across customers at low marginal cost (Baldwin and Clark, 2000; Tiwana et al., 2010). Network effects, reinforced by data network effects, raise the value of participation as users and complementors join (Gregory et al., 2021; Karhu et al., 2024; Rochet and Tirole, 2003). When both modularity and network effects are involved, scalability becomes a platform design property (Cennamo, 2021; Cennamo and Santaló, 2019).

Cyber-physical B2B platforms pose challenges for both modularity and network effects. Unlike B2C platforms, they serve small, specialized user bases under long sales cycles and tight regulatory and safety requirements (Jovanovic et al., 2022b), and they must reconcile demand for heterogeneous services with platform-based scalability (Salonen et al., 2026). Connecting a coherent platform core to legacy assets, proprietary protocols, and fragmented enterprise systems (within the platform owner, customers, and complementors) demands bespoke engineering (Cenamor et al., 2017; Salonen et al., 2026; Springer et al., 2025). Specialized user bases also lack the homogeneous populations on which network effects typically rely, so each additional participant's value depends more on their capabilities and fit (Anderson et al., 2022; Springer et al., 2025). Furthermore, customers in safety-critical and regulated industries may restrict the data flows that would activate data network effects (Salonen et al., 2026) and adoption of novel digital solutions (Randhawa et al., 2024).

The reason for the scaling challenges of B2B platforms lies in their meta-organizational character, as well as the other relational factors that characterize the interdependence within B2B ecosystems (Aarikka-Stenroos and Ritala, 2017). Their governance relies on control rights, which denote enforcement authority, and decision rights, which denote autonomy over platform assets (Springer et al., 2025). However, in B2B platform ecosystems, the right to decide is often decoupled from the power to enforce. The assets, data, and channels on which expansion depends are distributed across installed bases, customer information technology and security environments, dealer networks, and complementor relationships. The actors who hold them remain autonomous from the orchestrator (Salonen et al., 2026; Springer et al., 2025). This unsettles the assumption that conversion happens within the scaling organization; in fact, scalability research has largely examined alignment within domains over which a firm exercises substantial authority (Coviello et al., 2024; Jansen and Tippmann, 2026) and distinguished initiatives, organizations, and ecosystems as objects of scaling (Tippmann et al., 2025). However, an industrial B2B platform offering cuts across these levels, and often involves a lack of control and authority due to the meta-organizational and B2B market characteristics. Part of the work of converting scalability into scaling therefore moves outside the scaling organization.

Recent work on platform and servitization failure supports this view. For example, Randhawa and Springer (2025) trace industrial B2B platform failures to misalignments across identity, architecture, and network effects, with trust and stakeholder commitment mediating between technical design and market adoption. In another study, Sun and Oliva (2026) show how commitment, capability development, and scalability problems become consequential at different stages of servitization. What remains open is whether the trust and commitments an orchestrator secures with one customer or partner can be reused with the next as the platform expands, and if not, why.

### 2.3. Where bottlenecks recur: three loci of platform scaling

Drawing on platform ecosystem research, we distinguish three loci at which scaling challenges recur: the platform core, the customer boundary, and the ecosystem. Adapting the ecosystem notion of a bottleneck as a component that constrains the performance of the whole system (Baldwin, 2015; Hannah and Eisenhardt, 2018), we define a bottleneck as a condition that must be addressed for the next expansion step to proceed and that returns with each new customer, market, or partner. A bottleneck is thus relative to a given step: a condition already settled for one expansion may impede another. A locus is where the dependency blocking that step must be addressed. It is identified by whose decision or capability the step requires, not by where the technology is installed. Tensions are competing demands that recur at a locus: two requirements that must both be met for the platform to expand, although meeting one makes the other harder to meet, as with openness and control in platform governance (Cennamo and Santaló, 2019). Whereas a bottleneck can be addressed for a particular expansion step, the tension behind it persists and returns as the platform scales further.

At the core, the modular separation that lets new functionality be configured rather than rebuilt must be built against accumulated legacy and inherited assumptions about what a platform is for (Tilson et al., 2010; Van Dyck et al., 2024). At the customer boundary, value depends on operational data that customers own and control. Access is therefore settled connection by connection and governed through boundary resources that balance openness against control (Cennamo and Santaló, 2019; Otto and Jarke, 2019). Customers restrict these flows over data security and appropriation concerns, including the fear that the platform provider may become a competitor (Friedrich et al., 2025; Springer et al., 2025). Governing these flows thus defines a platform's scope as much as its architecture does (Gawer, 2021). In the ecosystem, customers, complementors, and other market actors participate according to their own capabilities and incentives rather than the offering's technical readiness, so diffusion is bounded by the slowest complementary innovators (Adner and Kapoor, 2010; Randhawa and Springer, 2025). The small, specialized user bases and bespoke operations of B2B settings, noted above, tighten this bound (Anderson et al., 2022; Salonen et al., 2026).

In short, platform and scalability research locates where scaling challenges recur and explains how reusable arrangements are designed, governed, and transferred (Coviello et al., 2024; Springer et al., 2025). It says less about how orchestrators address the bottlenecks that recur at each locus when the cooperation that expansion requires lies outside their authority. This is the question our analysis takes up.

## 3. Method

### *3.1. Research design and case selection*

We adopted a qualitative multiple-case study design that combines inductive theory building with theory elaboration (Eisenhardt, 1989; Ketokivi and Choi, 2014) to investigate how platform orchestrators in cyber-physical B2B ecosystems address the bottlenecks that impede the conversion of scalability into scaling. We entered with an established problem, the conversion of scalability into scaling, and with the three loci at which platform research locates recurring scaling challenges. The cases specified what recurs at each locus and how orchestrators respond to it. A multiple-case design suits a phenomenon that is under-theorized and whose mechanisms are likely to differ across firms. Contrast across cases reveals patterned variation that a single case might mistake for idiosyncrasy and that a survey would have to presuppose (Eisenhardt, 1989; Siggelkow, 2007). A moderate number of cases allowed us to examine each incumbent in depth while comparing cases to identify recurring patterns across contexts (Eisenhardt, 1989).

We study scaling from the perspective of the platform-orchestrating firm. This is a deliberate design choice and scope condition. Decisions about what to standardize, what to expose, and how much autonomy to grant partners are made by the orchestrator and require visibility across the platform core, the customer boundary, and the wider ecosystem. The same perspective bounds our claims. Our informants describe what their firm decided, tried, and observed, so customers, dealers, and complementors appear in our data as the orchestrator sees them. Statements about scaling report managers' accounts of recurring work, not measured efficiency. A bottleneck denotes a recurring condition that informants identified as consequential for an intended expansion, not a formally estimated capacity limit.

We purposefully selected five global industrial incumbents, anonymized as Alpha, Beta, Gamma, Delta, and Epsilon. Each owns and operates a B2B digital platform built around an installed base of equipment and related services, and each has invested substantially in digital servitization. Their platforms are meta-organizational ecosystems built on cyber-physical foundations (Springer et al., 2025). Each case comprises the focal incumbent's platform-related scaling activities, not the growth of the corporation as a whole. Case selection followed theoretical sampling (Eisenhardt and Graebner, 2007) and three criteria. First, each firm has a long history in physical products and a large installed base onto which its digital platform was layered, the cyber-physical context in which scaling bottlenecks are particularly visible. In addition, each firm is an established incumbent, with typically tens of thousands of employees and a global reach. Second, the firms differ in platform maturity, technical architecture, and ecosystem configuration, which allowed us to compare how they encounter and address similar bottlenecks under different conditions. Third, in each firm we could interview managers with direct responsibility for digital services, platforms, and related sales and operations, which provided several functional perspectives per case. Because all five firms had already launched platforms connecting industrial assets, the sample directs attention to why an operating platform remains difficult to scale rather than to how such a platform is built. The platforms range from pilot to commercial scaling, while the sample is not a matched comparison of successful and unsuccessful platforms. Table 1 summarizes the case profiles.

### *3.2. Data collection*

We conducted 21 semi-structured interviews between November 2025 and March 2026 with senior managers and experts directly involved in developing and commercializing the case firms' digital platforms. Informants held roles spanning digital business, research and development, platform and data architecture, service sales, and ecosystem-facing functions (e.g., Head of Digital Business, Chief Technology Officer, Chief Architect, Offering Director, Head of Customer Success and Services, and Digital Application Lead). Their experience in their firms ranged from three to more than twenty-six years (Table 2). We identified initial informants through the authors' industry contacts and further informants through snowball sampling, in which early respondents recommended colleagues closely involved in platform development or scaling initiatives (Eisenhardt and Graebner, 2007). We deliberately sought respondents from different functions and hierarchical levels, so that technical and organizational perspectives on scaling were both represented and no single function dominated a case.

The interview protocol covered three themes: (1) current digital services and platform architecture; (2) perceived scaling bottlenecks and the responses applied to them; and (3) emerging scaling strategies, including how firms work with customers, dealers, and external partners. Questions were open-ended, and informants were encouraged to illustrate their answers with concrete examples. We asked follow-up questions when clarification was needed (Miles and Huberman, 1994). Interviews were conducted via Microsoft Teams and audio- and video-recorded with participants' consent. They lasted 57 to 106 min (mean $\approx$ 74 min), totaling approximately 26 h, and were automatically transcribed and manually corrected by the first author. Data collection ended when additional interviews no longer surfaced distinct bottlenecks, responses, or tensions within the sampled cases, consistent with saturation logic (Glaser and Strauss, 2017). This judgment concerns the sampled managerial accounts and is not exhaustive coverage of the wider ecosystems.

Secondary data, consisting of annual and sustainability reports, investor presentations, product and platform documentation, and trade-press coverage, served to develop our understanding of the cases and their platform initiatives, and to triangulate the interview findings. These documents were not coded, and all first-order concepts were derived from the interview transcripts. We made this choice because public documentation on industrial digital platforms is largely promotional and offers little access to the internal interpretations, tensions, and decisions central to our analysis. Documentary evidence therefore played a contextual and corroborative role, particularly for organizational and platform descriptions, and did not independently verify managers' interpretations of customer or partner behavior.

**Table 1**
Descriptions of the platform case firms.

| Case | Alpha | Beta | Gamma | Delta | Epsilon |
| --- | --- | --- | --- | --- | --- |
| Industry | Transportation systems | Industrial automation, electrification and marine systems | Marine and energy systems | Industrial components and systems | Agricultural and forestry machinery |
| Main products and services | Transportation equipment with installation, maintenance, and modernization services | Electrification and automation products and systems with lifecycle services | Power and propulsion systems for vessels and power plants with lifecycle services | Power electronics components, such as drives, built into machines and plants, with aftermarket services | Agricultural and forestry machinery with parts and services |
| Customers of the case | Building and property owners and managers, from large accounts to small residential customers | Shipowners and operators across vessel segments, and industrial asset owners | Shipowners and operators across shipping segments, from large fleets to smaller operators | Machine builders (OEMs), system integrators, and industrial end users in many industries | Forestry contractors and forest companies, mostly small and medium-sized firms |
| Sales and service channels | Own sales and service organizations in each country; distributors in some markets; partners that embed its services | Own sales and service units, supported by channel partners and local dealers | Own sales and global service network; distributors for some standardized products | Country sales companies grouped into regions, selling to OEMs, system integrators, and end users, also through distributors | Dealers that sell and service the machines in each market |
| Platform focus | Connected assets and condition-based services across multi-brand installed base (maintenance, people flow optimization) | Telematics-style monitoring and fleet-level digital services for distributed industrial assets and equipment | Vessel performance management and integrated energy optimization platform for maritime and energy installations | Component-level monitoring and analytics platform integrated into original equipment manufacturer (OEM) and system integrator ecosystems | Machine-level analytics, telematics, and operator-performance services for forestry machines, with dealer-enabled digital offerings |
| Platform maturity | Commercial scaling | Commercial scaling | Scaling through selected customers | Pilot to early commercialization | Early commercialization |
| Company turnover (approx., to the nearest EUR 10 billion) | ~10B | ~30B | ~10B | ~10B | ~50B |
| Interviews | 6 | 3 | 3 | 5 | 4 |

### *3.3. Data analysis*

The analysis followed Gioia-style inductive theorizing in four stages: open coding, first-order concepts, second-order themes, and aggregate dimensions (Gioia et al., 2013). We first read the interview material several times and wrote short analytic memos on emerging ideas (Braun and Clarke, 2006). The three loci outlined in Section 2.3 served as analytic units. Within each unit, we developed first-order concepts and second-order themes inductively from informant accounts rather than specifying them in advance (Gioia et al., 2013). The process was iterative: at each stage, we returned to the transcripts to check that emerging concepts remained grounded in the data. In the first stage, line-by-line open coding in NVivo 15 captured participants' own terminology. It produced 282 in-vivo codes across the 21 interviews, each recording a concrete bottleneck or response in the informant's own words.

In the second stage, we compared the in-vivo codes within and across the five cases (Alvesson, 2011; Eisenhardt, 1989) and grouped them into 44 first-order concepts, recognizing when differently phrased problems were the same problem. For example, we initially coded two problems separately: firms losing track of equipment once it was sold through original equipment manufacturers (OEMs) and dealers, and platforms that did not fit customers' own systems, connectivity, or on-premises requirements. Comparison showed that both describe a platform unable to reach the assets it is meant to serve, so we merged them. Appendix A reports, for each second-order theme, the number of in-vivo codes and illustrative quotations with their informants and cases. These counts describe the coding structure, not the prevalence or importance of a theme.

In the third stage, we grouped related concepts into nine second-order themes of three kinds: bottlenecks, architectural responses, and relational responses (Gioia et al., 2013). Moving between the emerging themes and research on scalability, replication, and platform governance, we applied two decision rules (Eisenhardt, 1989). First, we identified bottlenecks by recurrence. A difficulty that was settled once while the platform was being built and did not return in later expansion steps was not treated as a bottleneck. Second, we classified the orchestrator's responses, that is, the actions taken to address a bottleneck, by whether the orchestrator could complete them alone. We coded a response as architectural when the orchestrator could complete it by building an arrangement reusable across settings, such as a data model, an API library, a deployment routine, or a channel support system. It was coded as relational when completing it required a particular actor's agreement, priority, or trust, such as a business unit's priority, a customer's permission to connect its assets, a dealer's allocation of selling hours, or a complementor's place on its development roadmap. This completion criterion separates creating an arrangement from securing its use, so a single initiative could fall on both sides. A dealer training program, for example, was architectural where it was rolled out to all dealers as a standard offering, and relational where it was used to convince individual dealers or salespeople.

In the fourth stage, we distilled the second-order themes into three aggregate dimensions, each combining one locus's bottleneck with its architectural and relational responses (Gioia et al., 2013). Each dimension is named by the tension that recurs at its locus. The tension at the customer boundary, openness versus control, is drawn from platform governance research (Cennamo and Santaló, 2019). The tensions at the platform core and in the ecosystem, rigidity versus renewal and reach versus readiness, are labeled from informants' accounts. For each tension, we also noted whether both competing demands belonged to the orchestrator or were split between the orchestrator and customers, partners, or the market. Cross-case analysis followed replication logic (Yin, 2018). We examined whether responses identified in one case appeared, possibly in modified form, in others, and used divergent observations to refine the boundaries of emerging constructs rather than to dismiss them. Constant comparison checked that each dimension was supported by evidence from multiple firms. Finally, we developed the propositions in Section 5 by relating the patterns across the three analytical units.

**Table 2**
Summary of the interviews and the sources of secondary data.

| Case company | No | Interviewees | Years of experience | Interview length (min) | Secondary data |
|---|---|---|---|---|---|
| Alpha | 1 | Business Development Manager | 3+ | 70 | Annual and sustainability reports; customer portal descriptions; speeches/interviews of top management; media coverage of digital services |
| | 2 | Head of R&D | 5+ | 70 | |
| | 3 | Director, Digital Service Operation | 14+ | 66 | |
| | 4 | Development Manager | 22+ | 63 | |
| | 5 | Business Development Manager | 12+ | 78 | |
| | 6 | Offering Director, Service Offering | 7+ | 63 | |
| Beta | 7 | Head of Digital Business | 9+ | 72 | Annual report; digital service roadmaps; service-portfolio descriptions; product and service brochures; press releases |
| | 8 | Global Sales Operation Manager | 7+ | 68 | |
| | 9 | Operation Network Manager | 18+ | 57 | |
| Gamma | 10 | Head of Customer Success & Services | 26+ | 106 | Corporate reports; blog posts and webinars; trade-press articles |
| | 11 | Analyst, Digital Technology and Partnerships | 5+ | 80 | |
| | 12 | Chief Architect | 17+ | 75 | |
| Delta | 13 | Senior Director, Customized Drives | 10+ | 86 | Annual and quarterly reports; investor presentations; product catalogs; analyst and trade-press articles |
| | 14 | Chief Technology Officer (CTO) | 7+ | 80 | |
| | 15 | Vertical Lead | 15+ | 90 | |
| | 16 | Senior Manager, Global Digital Business Development | 4+ | 63 | |
| | 17 | Head of Digital Business | 5+ | 63 | |
| Epsilon | 18 | Division Sales Manager, Europe | 22+ | 80 | Corporate reports; press releases; sector reports on forestry machinery |
| | 19 | Aftermarket and Digital Solutions Sales Manager | 25+ | 70 | |
| | 20 | Manager, Worldwide Forestry Product Support | 7+ | 73 | |
| | 21 | Digital Application Lead | 12+ | 73 | |

Two coding meetings of about 60 min each (January 20 and March 13, 2026) and several analysis meetings among the authors helped refine the themes, discuss alternative interpretations, and produce a consolidated data structure. A further round of analysis revisited the full data set, regrouped the first-order concepts, organized the second-order themes by locus, and applied the two decision rules. We discussed this round in a coding meeting on August 21, 2026, and produced the final data structure in Fig. 1. We followed established procedures to strengthen trustworthiness (Lincoln and Guba, 1985; Sinkovics et al., 2008). For credibility, we compared accounts across informants within each case and against documentary material. The authors, who represent different theoretical and empirical backgrounds, all engaged in the analysis and debated alternative interpretations (Patton, 2015). For transparency, we kept an audit trail of coding revisions, analytic memos, and decision rules. For confirmability, we discussed our preliminary data structure and findings in a 60-min workshop with one case company on May 11, 2026. Its feedback helped clarify our constructs and refine the wording of bottlenecks and responses. The workshop offered a plausibility check with one company, not validation across all five ecosystems.

# 4. Findings

In this section, we present our findings locus by locus, in the order of our data structure (see Fig. 1). For each locus, we first describe the tension that recurs there and whose demands compete in it. We then identify the recurring bottleneck and describe the architectural and relational responses through which orchestrators addressed it. Table 3 summarizes the evidence for each theme by case.

## *4.1. Rigidity versus renewal at the platform core*

The first locus lies inside the orchestrating firm, in the architecture, routines, and internal coordination on which the platform rests. Its tension is ***rigidity* versus *renewal***: the systems and routines that keep the current business running are the ones the platform must rebuild to serve the next product or market. Both demands belong to the orchestrator, which can therefore weigh them by its own decision, even when the decision is costly. However, while the orchestrator held formal authority over the core's design, business units and frontline staff decided whether to use what it built. The bottleneck was ***core entrenchment***: legacy systems and product-centric routines made the same development and integration work recur across product lines and markets. Orchestrators responded with ***core reconfiguration***, an architectural response that widened the range of settings the modular core could serve without being rebuilt. They also responded with ***internal legitimation***, a relational response that secured the cooperation needed to use it.

### *4.1.1. Core entrenchment*

Core entrenchment refers to the firm's own legacies, structures, and people that constrained expansion before customers or partners entered the picture. It took six forms: accumulated customization, heterogeneous installed bases, dispersed decision rights, product-centric assumptions, fragmented knowledge, and limited digital sales capabilities.

Digital offerings had to be layered onto systems built for product sales rather than recurring services. For example, Gamma described customization accumulated over two to three decades, until replacement became impractical. Because Alpha's markets used different technician tools, the same development had to be carried out two or three times. Beta operated thirty separate SAP instances, as its Operation Network Manager explained:

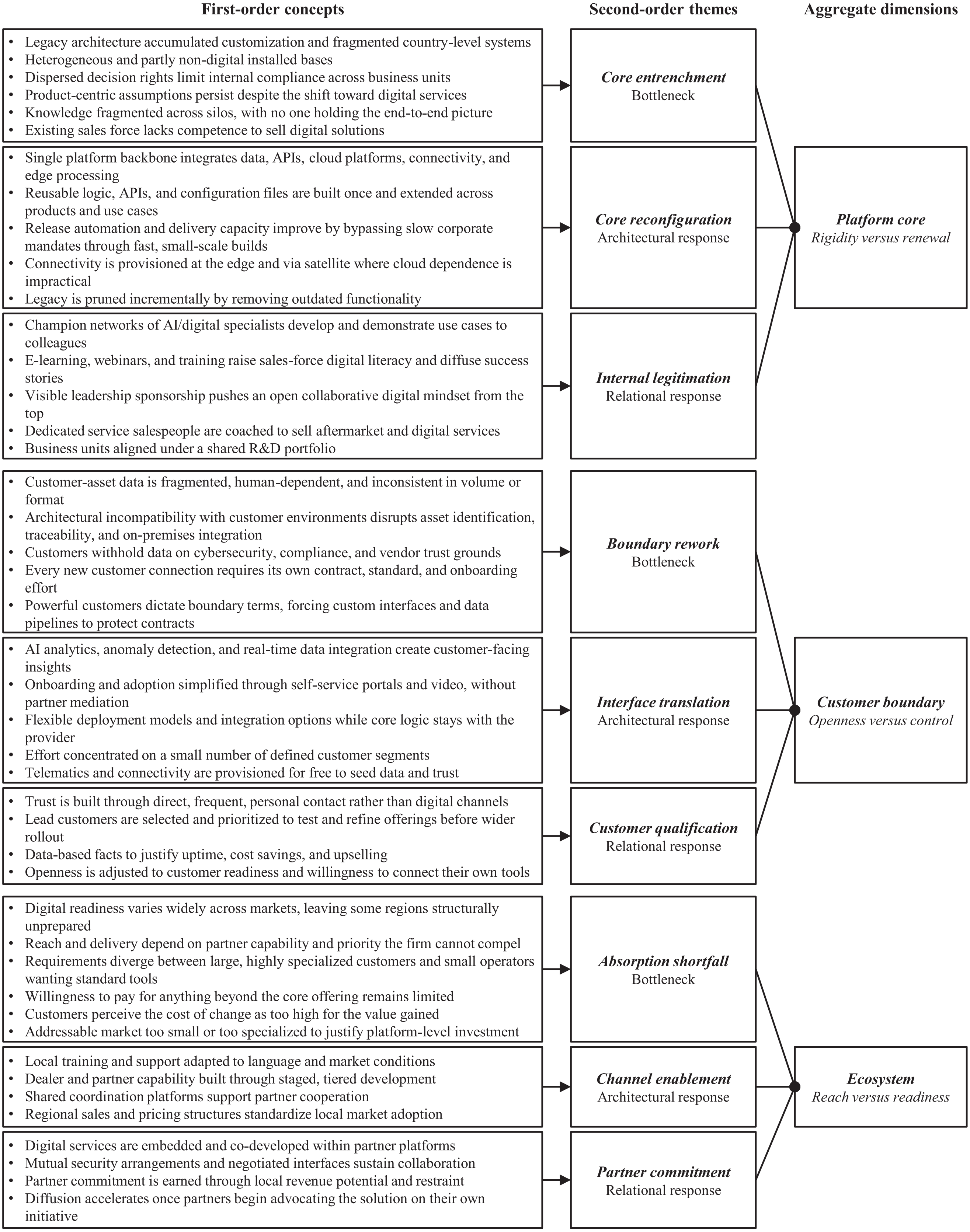

**Fig. 1.** Data structure: recurring bottlenecks and architectural and relational responses at three loci.

**Table 3**
Representative evidence by theme and case.

| Theme | Alpha | Beta | Gamma | Delta | Epsilon |
| --- | --- | --- | --- | --- | --- |
| Platform core: rigidity versus renewal | | | | | |
| Core entrenchment<br>*Bottleneck* | Different technician tools per market, so development was repeated two or three times; each market “doing its own things”; equipment units paid for sensors while service units benefited | 30 SAP instances: “you need to always do it in all the systems separately”; non-digital vessels requiring retrofits | Two to three decades of accumulated customization; product managers had to persuade whole departments; silo-bound reasoning | Older drive models with limited connectivity; hardware-oriented sales: “hard for our salespeople to feel comfortable selling something that is not 100% ready yet” | Layered responsibilities and recruitment vacancies left work undone |
| Core reconfiguration<br>*Architectural response* | Products built on a shared foundation; components that slowed development to be removed; in hindsight, more investment in legacy products' data quality | SAP as a common backbone and “one single technological platform”; API libraries; satellite types matched to needs | Data warehouse built under a narrow mandate; platform logic usable across all enabled assets; little-used features retired | Configurable core: “adding new features is quite straightforward”; automated testing, release, pricing, and renewals; stepwise core renewal | Machine-to-cloud data lake as a single API source; Starlink connectivity for remote markets; features turned on “with almost one click” |
| Internal legitimation<br>*Relational response* | *E*-learning, webinars, and community calls for salespeople; sales incentives tied to scaling digital services; digital moved onto the core agenda | – | AI champions demonstrating use cases; a company-wide program; shared R&D portfolio across units | Dedicated aftermarket sellers with incentives and monthly coaching; knowledge-sharing sessions; renewal framed as efficiency rather than job cuts | Success stories from one market repeated in others |
| Customer boundary: openness versus control | | | | | |
| Boundary rework<br>*Bottleneck* | Incomplete master data for nearly two million assets; on-premises requests the global cloud could not meet; customer-imposed architectures | Data-privacy resistance; no direct onboard connection without standards; customer-specific onboarding eroding margins; near-shore synchronization gaps | Renewal made conditional on a separate data pipeline; large customers with in-house teams reluctant to share data; instability from excess data | Partial connectivity for fear of hacking; demands for on-premises installation; advanced customers wanting only the raw data | Incomplete daily data because of operator behavior; corporate and reseller systems not fitted to forestry data |
| Interface translation<br>*Architectural response* | AI interface for about 40,000 technicians; QR-code videos; customer portals; equipment connected regardless of payment; priority customer segments | Weather routing focused on about 60,000 of an estimated 500,000 vessels | Anomaly-detection models and a large language model supporting experts | Controller-level analytics; self-service digital store; cloud, own-cloud, or on-premises deployment; software-based services sold with performance agreements | Operator-behavior reports enabling driver training; telematics offered free of charge |
| Customer qualification<br>*Relational response* | Regional managers building local relationships; safety-related justifications for smaller customers; not pushing markets “not ready yet” | – | Long-standing personal relationships with major accounts: “through that you build trust” | Co-development with customers “happier to collaborate”; choice between Delta's platform and customers' own systems | Personal contact: “even give my WhatsApp number”; staged release to technically savvy customers; lifecycle-cost evidence; service cheaper than self-maintenance |
| Ecosystem: reach versus readiness | | | | | |
| Absorption shortfall<br>*Bottleneck* | Complementor priorities: “we are not able to serve and scale up”; limited willingness to pay; faster adoption in digitally investing markets; largest accounts' demands beyond the standard setup | Fleet customer rejected per-vessel pricing; no control over channel partners' hiring | Smaller operators lacked capacity and needed standardized products; reliance on distributors' engineers and local presence | Conventional industries such as marine “just not ready yet”; setup costs weighed against service value | Market share followed dealer strength; global forestry-machine market of about 6000 units a year too small for third parties; customers and drivers not ready; shrinking customer base |
| Channel enablement<br>*Architectural response* | – | Virtual networks of regional experts for complex projects | Common partner platform for coordination and co-creation; standardized contracts for 85 distributors | Sales companies grouped into regions under a central structure | Four-tier dealer development model; local-language training and factory support; country requirements built into standard packages |
| Partner commitment<br>*Relational response* | Services embedded in partners' offerings; partners selling co-developed solutions; long-term collaboration contract with a cloud provider | Working with different companies “to find a common way to standardize things” | Each distributor's agreement secured individually | Multi-industry partners; negotiated mutual data exposure; deals that did not proceed; supplier change for dashboard flexibility | Dealer engagement through visible revenue; development process agreed with each dealer; deployment only where local need existed |

*We have 30 different SAPs globally, and whenever you want to change something, you need to always do it in all the systems separately. It's pretty slow […]. That's slowing down the progress. (Operation Network Manager, Beta).*

Next, heterogeneous and partly non-digital installed bases bounded what the platform could reach. Alpha served equipment of many brands and ages, some of it a century old, all of which needed integration from the asset to the cloud. In maritime, deployment required retrofitting hardware onto vessels without digital infrastructure, as Beta's Head of Digital Business explained:

*We cannot actually scale because you need to build something like physical on every vessel. So, these vessels, which are built before 5 or 10 years from now, they are not digital. So, you need to turn them into digital vessels, and you need to build data collection aboard the vessel. (Head of Digital Business, Beta).*

Moreover, dispersed decision rights and product-centric assumptions reproduced this entrenchment inside the organization. Formal authority resided centrally, but units pursued divergent priorities. For instance, at Alpha, equipment units paid for sensors while service units received the benefits. At Gamma, product managers had to persuade entire departments, including engineers who resisted change. Systems, pricing logics, and messaging also remained calibrated to customized equipment rather than recurring subscriptions. Beta's factory-oriented systems, for example, could not support low-value subscriptions without major process changes, and Alpha's technically sound messaging lacked the value articulation customers needed.

Knowledge fragmentation compounded the problem. At Epsilon, layered responsibilities and recruitment vacancies left work undone. When updates on features, technical limitations, and roadmap choices did not reach everyone concerned, frontline staff promised what could not be delivered. A Business Development Manager at Alpha described the breakdown:

*Maybe you discuss it with people you think are relevant, but this information can be relevant to someone that you don't consider, and the salespeople are […] telling the customer that this feature is available when actually it's not, because it has just been removed an hour earlier. (Business Development Manager, Alpha).*

Finally, sales organizations built around hardware struggled to sell offerings that required iterative learning with customers. Alpha's sales teams, skilled in selling maintenance contracts and new equipment, needed extensive training to communicate value beyond hardware or repair metrics. A Senior Manager at Delta described the shift required:

*So, one of the biggest challenges in my commercial strategy for the digital business is actually changing the mindset of our own sales colleagues. It's just hard for our salespeople to feel comfortable selling something that is not 100% ready yet. (Senior Manager, Global Digital Business Development, Delta).*

#### 4.1.2. Core reconfiguration

Core reconfiguration was the architectural response to core entrenchment. The orchestrator decided which core elements should remain stable and which should become configurable, so that legacy systems could be mediated or replaced over time. It operated through five moves: backbone integration, reusable platform logic, delivery acceleration, connectivity provisioning, and incremental legacy pruning.

Backbone integration consolidated fragmented systems into a shared architecture. For example, Beta moved toward SAP as a common backbone, and Alpha built its products on a shared foundation. Epsilon's machine-to-cloud project fed machine data into an enterprise data lake that served as a single source for API outputs. Reusable platform logic then separated stable from variable elements, so that new functionality could emerge through reconfiguration rather than reconstruction. Delta's Chief Technology Officer described the principle:

*As long as we don't need to change the core architecture of the platform and the interfaces toward the different modules, then adding new features is quite straightforward. We don't need to do software changes; the data configuration can be dynamic. […] By changing the application, we have different products for our customers. (Chief Technology Officer, Delta).*

However, reuse was conditional. Gamma wrote platform logic to be usable across all enabled assets, and Beta built API libraries to consume and share data. Yet expansion remained straightforward only when new applications fitted the functions and interfaces at the platform core, and effortful when they did not.

Delivery acceleration shortened the cycle from need to deployment. When the sanctioned route for consolidating systems proved too slow, Gamma's team secured a narrow mandate to work around it. Its Head of Customer Success & Services recalled:

*We came up with the suggestion that give us a server and a couple of months of time and mandate. And in a couple of months, we came back with the consolidated P&L [profit and loss statement] and sales funnel. We basically built the data warehouse that collected data from those systems. Users were working where they were. We didn't change their work at all. (Head of Customer Success & Services, Gamma).*

Delta, in turn, automated feature testing and release, and it extended automation to pricing updates and subscription renewals for its subscription customers. Connectivity provisioning extended reach where cloud dependence was impractical. Epsilon introduced Starlink satellite connectivity for remote markets, Gamma combined low-latency satellite links with processing aboard vessels to reduce transmission needs, and Beta used different satellite types for different needs. These moves widened technical options without removing the need for physical installation or service support.

Incremental legacy pruning removed outdated functionality piece by piece rather than through full replacement. Delta renewed its core step by step to keep maintenance sustainable, and Alpha planned to remove components that slowed development. Gamma retired features that few people used but that still consumed maintenance effort, and it informed the remaining users directly. Its Analyst in Digital Technology and Partnerships explained:

*Over time, we realized that some legacy functionality simply wasn't used but still required maintenance. So, we decided to take it out. Even though a handful of people were using it. (Analyst, Digital Technology and Partnerships, Gamma).*

Reconfiguration thus changed what the core could carry. Whether business units and salespeople would carry it forward was a separate question, taken up through internal legitimation.

#### 4.1.3. Internal legitimation

Internal legitimation was the relational work of making platform renewal accepted and actionable inside the firm. Although the core was formally under the orchestrator's authority, salespeople had to understand and sell the new services, business units had to prioritize digital development, and engineers had to coordinate across silos. Architecture alone could not secure this cooperation.

Champion networks translated technical possibilities into use cases that colleagues could recognize. For example, Gamma assembled a group of artificial intelligence (AI) champions, who developed use cases and demonstrated them internally. Its Head of Customer Success & Services explained:

*We assembled a team of so-called AI champions. They are basically a group of like 10 people who are enthusiastic from the start. We meet weekly and develop various use cases and then tell everybody how those use cases can help us. (Head of Customer Success & Services, Gamma).*

Education and success stories extended this work beyond the champions. Alpha used e-learning, webinars, community calls, and videos to build salespeople's understanding, and Delta ran knowledge-sharing sessions across teams. Epsilon used success stories to show how practices that worked in one market could be repeated elsewhere.

Leadership sponsorship gave digital initiatives standing beyond isolated technical teams. Gamma's senior management launched a company-wide program to establish common architectures, data standards, and collaboration spaces, while Alpha worked to move digital from a marginal priority onto the core agenda. Delta framed renewal as a matter of efficiency and profitability rather than workforce replacement, and it created dedicated service-sales roles with incentives tied to aftermarket revenue. Its Senior Manager for Global Digital Business Development described how the people in these roles were coached:

*So, all the aftermarket services, including digital, we now have specific people selling them, and that has made it much easier, because their incentives are in the aftermarket. I have monthly calls with them, bring in technical experts, show the dashboards and customer cases, and in that way, we slowly, step by step, build their knowledge. (Senior Manager, Global Digital Business Development, Delta).*

More importantly, Delta's initiative shows how internal legitimation worked. The roles and incentives provided a structure that could be rolled out across regions, but salespeople's effort still had to be secured through the monthly calls, expert involvement, and customer cases. Gamma's shared R&D portfolio, which aligned separate units around opportunities for reuse, followed the same pattern. At the platform core, the orchestrator could decide the structure, but it could not decide the cooperation the structure was meant to produce.

## *4.2. Openness versus control at the customer boundary*

The second locus is the interface between the platform and an individual customer's assets, systems, and operating practices. Its tension is ***openness* versus *control***: useful services require access and interoperability, while customers retain interests in security, confidentiality, and operational autonomy. Unlike at the core, the two demands belong to different parties. The customer controls the assets, data, and permissions on which the service depends, so the orchestrator cannot set the balance alone and must agree it with each customer. The bottleneck was ***boundary rework***, the recurring effort of making the platform usable in each customer environment. ***Interface translation*** provided the architectural response, and ***customer qualification*** the relational one.

### *4.2.1. Boundary rework*

Boundary rework refers to the recurring work of re-establishing data access, technical compatibility, and contractual terms with each customer the platform reaches. It arose from fragmented customer data, incompatible technical environments, restrictions on data sharing, repeated integration projects, and customers' control over boundary terms.

First, more data did not make services more scalable. Alpha's attempt to collect every possible data point overloaded storage and transmission capacity, destabilized the platform, and added little service value. Gamma faced instability from excess data, while Beta found data either too sparse or too dense for insight. At Epsilon, data arriving in the cloud were sometimes incomplete because operators skipped sending their daily reports, and corporate data tools did not fit forestry machines. Its Digital Application Lead explained:

*It's somewhat fragmented. Some of it is because […] corporate data infrastructure and tools were built around the larger agricultural division and don't fully support how data comes from forestry machines. (Digital Application Lead, Epsilon).*

Next, incompatibility with customer environments disrupted asset identification, traceability, and local integration. Alpha's Director of Digital Service Operation explained why its global cloud platform could not accommodate customers who insisted on local control:

*We have one global platform. Some customers ask that this cloud-based platform is kind of really great, but we want it on premises. And then we are like, it's not possible in this kind of cloud world, especially as we don't have our own cloud. (Director, Digital Service Operation, Alpha).*

Asset traceability also depended on data maintenance. Alpha's master data for nearly two million installed assets were often incomplete, sometimes requiring a site visit to identify a unit. Beta found that unfiltered data from OEMs obscured traceability, and that vessels synchronizing only near shore left weekly gaps.

More importantly, customers' security and confidentiality concerns limited which technically possible connections were activated. For instance, Delta's factory customers accepted only partial connectivity for fear of hacking, and others demanded on-premises installation. Beta's Global Sales Operation Manager described the concern:

*The biggest challenge is the resistance due to data privacy and data accuracy. The customers may have concerns about how their data is used outside the scope of their purposes […]. It still might be a little bit challenging to embrace the idea that I'm sending the data and I'm trusting the compliance of my vendor in a way that the data is going to be protected. (Global Sales Operation Manager, Beta).*

Finally, each new customer connection became a separate integration and governance project. Beta saw margins eroded by customer-specific onboarding and contracting, and Alpha found that misunderstood customer requirements surfaced only after launch. Powerful customers made the problem worse by imposing their own terms. A major Gamma customer made renewal conditional on a separate data pipeline, and Alpha adapted to third-party architecture that customers insisted on. Customer leverage and technical heterogeneity thus jointly limited standardization: a reusable contract or interface reduced the work, but each customer still had to agree to its use.

### *4.2.2. Interface translation*

Interface translation adapted the offering to customer heterogeneity while preserving the platform's core logic. It was architectural because it worked through analytics layers, self-service tools, deployment options, segment focus, and free connectivity that could be reused across customers. Its availability did not complete the connection, however: implementation still depended on each customer's systems, permissions, and readiness.

Analytics layers absorbed variation in the underlying data. For example, Delta performed calculations and anomaly detection at controller level and transmitted only formalized indicators. Alpha replaced internal decks for roughly 40,000 technicians with an AI interface that answered on-site questions. Epsilon turned machine data into comparable reports on operator behavior, which allowed it to sell driver training and coaching as a separate service.

Self-service tools reduced repeated assistance. Delta let customers order and configure services through a digital store, and Alpha replaced ninety-minute technician sessions with QR-code videos on installed units. Alpha's Development Manager described portals designed around customers' recurring needs:

*The idea is that they don't need to call us for invoices or equipment status; they can just go there, take the information themselves, and see the status remotely. (Development Manager, Alpha).*

Flexible deployment preserved the shared core while accommodating boundary requirements, as customers could choose among the provider's cloud, their own cloud, and on-premises systems. In contrast to Alpha, Delta moved beyond a cloud-only offer. Its Senior Manager explained:

*When we started with digital solutions, we only had cloud deployment for remote monitoring. Then we realized that many customers wanted remote monitoring without connecting to the cloud, an on-premises solution. It is more liked by the customers because they don't have security concerns and the complexity of connecting OT with IT. (Senior Manager, Global Digital Business Development, Delta).*

Orchestrators also bounded the variation they had to serve. For instance, Beta focused capabilities such as weather routing on roughly 60,000 of an estimated 500,000 vessels, and Alpha treated the choice of priority customer segments as a precondition for scaling. Free connectivity, in turn, changed the adoption proposition. Epsilon offered telematics free of charge, a deliberate departure from its commercial logic:

*It has been partly a strategic thing. We offered telematics for free because the value was also for us, keeping machines connected and collecting data globally. We wanted to keep machines connected even for customers who would not necessarily pay for the connectivity. (Manager, Worldwide*

*Forestry Product Support, Epsilon).*

Alpha likewise connected equipment without requiring payment for the digital service, valuing data generation over direct sales. These policies reallocated the costs and benefits of connection and provided a broadly available connection pathway. However, whether connected customers became paying ones remained a relational question.

#### 4.2.3. Customer qualification

Customer qualification was the relational response to boundary rework. It worked through direct personal contact, lead customers, evidence of value, and openness adjusted to each customer's readiness. Unlike interface translation, whose results could be reused, what qualification achieved was tied to the customer with whom it was built.

First, trust around data access and connectivity was built through frequent personal contact rather than digital channels. For example, Gamma relied on long-standing relationships with major accounts, and Alpha assigned regional managers to build local relationships. For Epsilon's small forestry customer base, daily or weekly contact reflected a customer's situation better than digital tools could. Its Manager of Worldwide Forestry Product Support explained:

*I got myself to go to the forest to understand their work, have personal discussions, and even give my WhatsApp number. I still say that the human-to-human connection is the biggest and most important way of moving things. (Manager, Worldwide Forestry Product Support, Epsilon).*

Second, lead customers served to test and refine offerings before wider rollout. Epsilon released capabilities first to technically savvy customers and promoted them outward once local fit was confirmed, and Delta sought customers willing to co-develop a clearly defined value proposition. Each further customer, however, still had to accept the configuration and terms for itself.

Third, operational evidence made value credible. Alpha offered smaller customers safety-related justifications, and Epsilon used its own machine data to shift the sales conversation from purchase price to lifecycle cost. Its Division Sales Manager for Europe explained:

*We can move the sales process away from just the initial purchase price and lean more toward a lifecycle approach. […] We can justify lower operating costs and higher uptime based on the facts gathered by our product. (Division Sales Manager, Europe, Epsilon).*

Overall, orchestrators adjusted openness to each customer's readiness. Delta let customers choose between its platform and their own systems, and where customers or markets were not ready, managers avoided forcing adoption. Interfaces and value demonstrations thus made adoption easier to accept, but each customer still decided whether to accept it.

### 4.3. Reach versus readiness in the ecosystem

The third locus extends beyond the individual customer to the dealers, complementors, and markets through which offerings diffuse. Its tension is ***reach* versus *readiness***: reach is the orchestrator's demand, but the capability and willingness to take up the offering rest with markets and partners it does not direct. Unlike at the customer boundary, there is no single counterpart with whom to agree the balance, so the division between the two demands is sharpest here. The bottleneck was ***absorption shortfall***: offerings that were technically ready met markets and partners without the capabilities, incentives, or demand to take them up. ***Channel enablement*** provided the architectural response through support structures that could be applied across partners. ***Partner commitment*** provided the relational one, developed with each dealer or complementor.

#### 4.3.1. Absorption shortfall

Absorption shortfall refers to situations in which orchestrators could technically extend the platform into new markets and segments, but those markets were not prepared for what was already on offer. It reflected differences in digital readiness, partner capability, customer

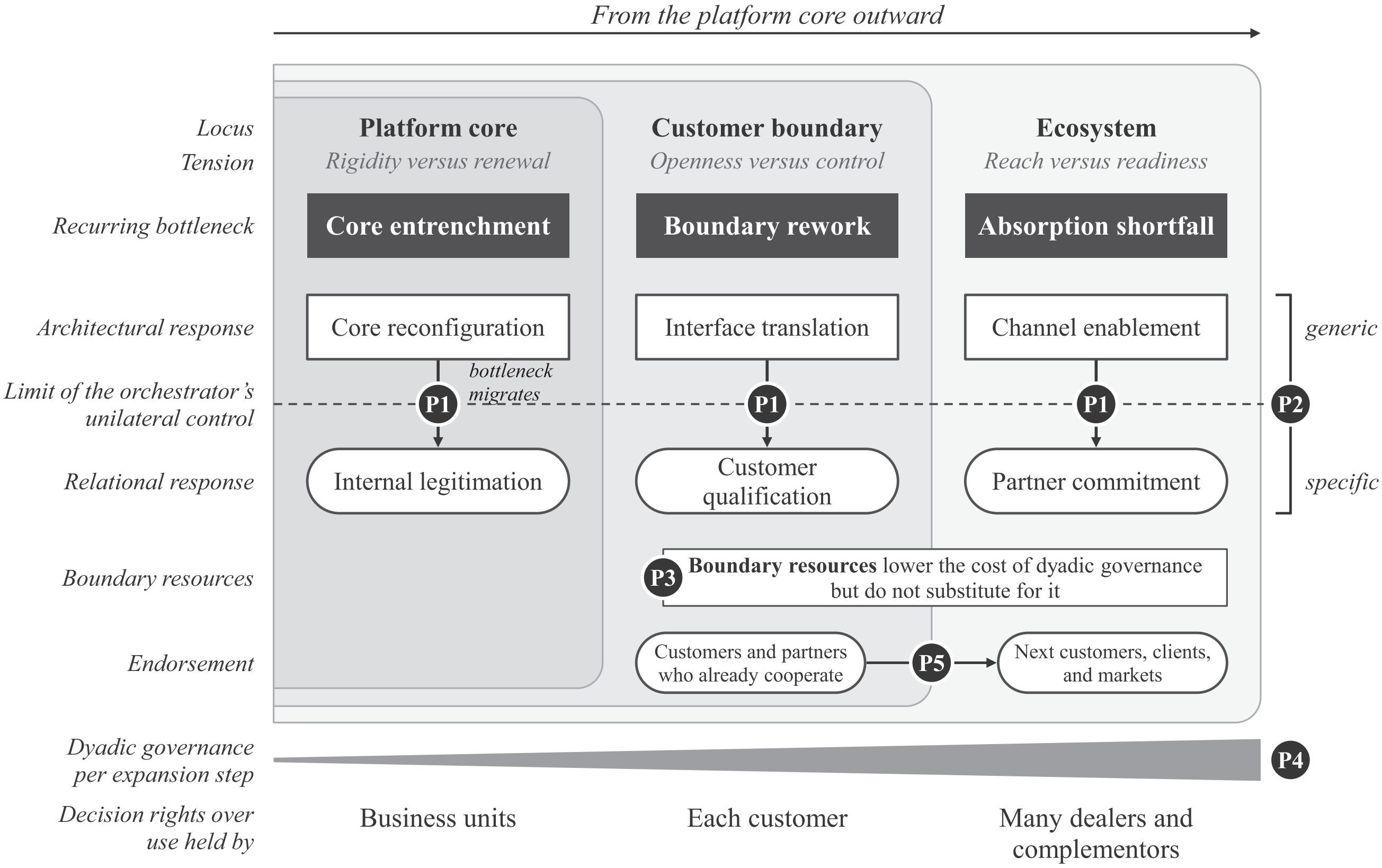

**Fig. 2.** Mechanisms of scalability without scaling: propositions P1-P5 across the three loci.

requirements, willingness to pay, the perceived cost of change, and market size.

First, digital readiness varied across markets. Routines, incentives, and investment priorities often made connectivity, data sharing, and process change look burdensome rather than valuable, so offerings could be technically ready but commercially premature. For example, Epsilon contrasted data-oriented forestry customers with regions where even mechanized equipment had limited relevance. Alpha described faster adoption in digitally investing Asian and Nordic markets than where public or market investment was weak. A Senior Manager at Delta observed:

*There are some of the industries and some of the regions that are just not ready yet for digital. They're just still very conventional. Marine, for instance, I don't see a big pull from the market on “let's get fully digital and let's share the data.” (Senior Manager, Global Digital Business Development, Delta).*

Second, reach and delivery depended on partners' capabilities and priorities, which the orchestrator could not compel. Epsilon's market share followed the strength of its local dealers, and Gamma valued distributors for the engineers and local presence it lacked. More importantly, even payment could not secure a complementor's priority, as Alpha's Offering Director explained:

*Even if we were ready to pay money for some third party who is using our data, they might not have the resources, or the prioritization for us, or might not have the interest, or they will just simply push it too far in their development funnel. So that is a big problem. So, it means that we are not able to serve and scale up. (Offering Director, Service Offering, Alpha).*

Third, requirements diverged across segments. Alpha's largest accounts demanded cybersecurity and integration beyond its standard setup, while Gamma's smaller operators lacked the capacity to drive improvement and needed standardized products. What appears as boundary rework in one relationship thus becomes, across a segment, a limit on ecosystem-wide expansion.

Finally, limited willingness to pay and small markets set further limits. Customers often treated digital services as additions to the core offering rather than as value in their own right. For instance, a Beta fleet customer rejected per-vessel pricing across a large installed base, and Delta's customers weighed setup costs against the value of monitoring a minor component. The global forestry-machine market, at about six thousand units a year, was too small a market to attract third-party investment. In these situations, technical availability could not substitute for a business case that customers and complementors found attractive.

### *4.3.2. Channel enablement*

Channel enablement made partner support repeatable across markets. Rather than securing readiness with each partner, orchestrators built structures that could be reused and adapted locally: tailored training and support, staged capability development, shared coordination platforms, and regional sales and pricing structures.

For example, Epsilon combined formal training, local-language delivery, and factory support so that dealers could explain digital offerings to their customers. Beta created virtual networks of regional experts that local dealers could draw on for complex projects without holding all the expertise themselves. Epsilon also developed dealer capability through a four-tier model rather than a single global standard. In digitally advanced markets such as Finland and Sweden, dealers had to reach the fourth tier to offer machine monitoring and operator coaching. In less mature markets such as Romania, dealers remained at the first tier, focused on equipment and spare parts, with a roadmap for building digital competence. Epsilon's Aftermarket and Digital Solutions Sales Manager linked this path to the dealers' own commercial rationale:

*Digital success is still driven by local people supporting customers, so we need to justify that the hours they spend on these digital products really create revenue for them […]. That is why we have defined dealer-development phases, step-by-step training and support […]. A strong local dealer channel is really the key. (Aftermarket and Digital Solutions Sales Manager, Epsilon).*

Shared coordination arrangements reduced isolated bilateral work. Gamma's common platform let partners see what others were doing, coordinate around shared problems, and contribute to parallel development. Delta grouped its sales companies into regions, replicating a centrally designed structure across markets while keeping local customer contact. Orchestrators also codified the terms of participation. Epsilon built country-specific requirements, such as mandated insurance for fire-suppression systems, into standard packages as fixed items rather than negotiating them each time, and Gamma onboarded eighty-five distributors using standardized contracts. Together, these practices made channel support reusable, but whether a partner used it depended on that partner's own reasons to invest in digital work.

### *4.3.3. Partner commitment*

Partner commitment was built within each relationship rather than provided in advance. Orchestrators embedded and co-developed digital services with individual partners, negotiated interfaces and security arrangements, demonstrated local revenue potential, and created conditions for partners to advocate the offering themselves. Even where contracts were standardized, as at Gamma, each distributor's agreement still had to be secured individually.

Embedding made digital services relevant through another actor's value proposition. Alpha's standalone service lacked the breadth to be promoted directly to end customers, so Alpha embedded it in partners' access-control offerings and supplied APIs to facility-management software providers, robot manufacturers, and cloud platforms. Delta drew on multi-industry partners to develop solutions beyond its own sector expertise. Alpha's Business Development Manager explained the logic:

*We embed our digital services into their offering. It does not make sense for us to go directly to the end customer and promote our solution, because it is not relevant enough on its own. But when they decide on the broader solution, then we have a chance to be included and to scale. (Business Development Manager, Alpha).*

Security arrangements and negotiated interfaces shaped whether collaboration proceeded. Delta emphasized mutual exposure when each party could see the other's operational data. It also described deals that did not proceed when compatible arrangements could not be agreed, sometimes because the counterpart preferred to build its own platform. Epsilon secured dealer engagement by showing that hours spent on digital products produced visible revenue, and through restraint, deploying offerings only where local need and willingness existed. When Delta changed a supplier to gain flexibility in customer dashboards, partner selection widened its architectural options. However, it changed which supplier Delta depended on, not whether it depended on one.

Finally, partner commitment became most visible when partners began to promote the offering themselves. In several cases, construction and access-solution partners marketed co-developed solutions to their own clients and included them in bundled offers. Alpha's Business Development Manager described the dynamic:

*With this side flow solution, we developed together with a Finnish construction company, we now hear from many parties that they are doing the sales themselves, pitching our solution to other stakeholders. That is the strongest recommendation you can get: your customer promoting your product to others. (Business Development Manager, Alpha).*

Commitment could thus spread through partners' willingness to advocate rather than through the orchestrator's provision, but each further counterpart still decided whether to take part.

# 5. Mechanisms of scalability without scaling

At each locus, orchestrators paired architectural and relational responses. The arrangements they built could be reused, while the cooperation needed to use them had to be secured again. This section explains why by developing five propositions. Fig. 2 summarizes our findings and shows where each of the five propositions applies, from the platform core outward. It illustrates how, at each locus, the bottleneck migrates from technical to relational components as architecture resolves technical bottlenecks (P1), and how architecture makes the technical complementarities of an offering generic while its relational complementarities remain specific to each customer and partner (P2). Boundary resources lower the cost of dyadic governance at the customer boundary and in the ecosystem, but do not substitute for it (P3). Dyadic governance grows as decision rights become more dispersed, from business units to each customer to many dealers and complementors (P4), and relational components scale mainly through endorsement by participants who already cooperate (P5). Next, we elaborate on each of the five propositions.

### *5.1. Bottlenecks migrate from technical to relational components*

Ecosystem research defines a bottleneck as a component whose performance limits the whole system (Baldwin, 2015). It shows that bottlenecks move as ecosystems develop, and that firms do best when they track them (Adner and Kapoor, 2010; Hannah and Eisenhardt, 2018). This research typically treats bottlenecks as technical components or complements, and platform architecture is the established way to remove them. Modularity separates a stable core from variable components, so each can be improved without redesigning the rest (Baldwin and Clark, 2000; Tiwana et al., 2010).

Our cases show what happens after architecture has done this work. Core reconfiguration removed technical bottlenecks by consolidating systems, separating stable from configurable logic, and pruning legacy functionality. The bottleneck did not disappear; it moved to components that are not technical: a business unit's priority, a customer's permission, a partner's commitment. These components cannot be redesigned because actors largely outside the orchestrator's authority control them (Springer et al., 2025). Architecture alone, including modularity and interfaces, is therefore insufficient to secure other actors' cooperation (Jacobides et al., 2024). Moreover, Jovanovic et al. (2022b) show that platform architecture, services, and governance co-evolve as industrial platforms expand. Our findings suggest why they co-evolve at different speeds: architecture accumulates through reuse, whereas each relationship's governance must most often be re-established bilaterally. *Scalability without scaling* is therefore the state in which architecture has removed the technical bottlenecks, while the relational ones remain.

***P1. As platform architecture resolves technical bottlenecks, the bottlenecks to further expansion migrate to relational components held by actors whose cooperation the orchestrator cannot unilaterally control.***

### *5.2. Architecture makes complementarities generic, but alignment stays specific*

Ecosystems exist where complementarities are specific and cannot be coordinated through hierarchy alone (Jacobides et al., 2018). Creating value therefore requires alignment, meaning mutual agreement among actors on their positions and the flows between them (Adner, 2017), as well as understanding the interdependencies between the ecosystem actors over time (Aarikka-Stenroos and Ritala, 2017). Realizing ecosystem value propositions also typically requires adoption by every intermediary in the chain before end customers can realize value (Adner, 2012). Platforms ideally reduce these coordination and alignment challenges by making complementarities generic: a standardized interface lets a complement work with any user without bilateral adaptation.

Our orchestrators made the technical complementarities of their offerings more generic through shared data models, configurable logic, and deployment options. The complementarity between the offering and each customer's installed base, processes, and data permissions remained specific, as did dealers' readiness in each market. Alignment reached with one customer or dealer did not carry over to the next. In relational terms, the responses produced relation-specific assets, whose value is bound to the dyad in which they were created (Dyer and Singh, 1998). Architecture thus makes the technical side of a B2B complementarity generic, but its relational side stays co-specialized to a particular actor. Each expansion step therefore requires establishing alignment anew.

***P2. Platform architecture makes the technical complementarities of B2B offerings generic but leaves their relational complementarities specific to each customer and partner, so alignment must be re-established at each expansion step.***

### *5.3. Boundary resources standardize the terms of participation, not the decision to participate*

Platform governance research explains how owners govern many complementors at arm's length through boundary resources such as interfaces, development kits, and standard agreements (Eaton et al., 2015; Ghazawneh and Henfridsson, 2013). Arm's-length governance keeps governance costs low and supports scalability, whereas dyadic, partner-specific governance co-creates more value at higher cost (Huber et al., 2017). In software platforms, arm's-length governance carries participation, and dyadic governance is reserved for partners with whom extraordinary value can be created.

Our orchestrators built boundary resources of this kind: interfaces, deployment menus, standardized contracts and packages, and tiered dealer programs. Yet every customer and partner still required dyadic work to take part at all. The reason lies in how rights are distributed. Decision rights over the assets and operational data on which services depend rest with customers and partners and are decoupled from the orchestrator's control rights. Boundary resources lowered the cost of each agreement but could not substitute for it. Formal and relational governance complemented, not substituted for, one another (Poppo and Zenger, 2002). In cyber-physical B2B platforms, dyadic governance is therefore a condition of participation, not an add-on for extraordinary value, and arm's-length governance alone cannot scale.

The three mechanisms vary in strength across loci because decision rights are dispersed. Platform ecosystems are meta-organizations, in which authority is not based on employment (Gulati et al., 2012; Kretschmer et al., 2022; Springer et al., 2025). At the platform core, the orchestrator holds both control and decision rights over design, but business units decide whether to use what it builds. At the customer boundary, each customer holds decision rights to their own involvement. In the ecosystem, they are further dispersed across many dealers and complementors, with no single counterpart. Moving outward, relational bottlenecks become more numerous, alignment more specific, and dyadic governance more necessary.

***P3. In cyber-physical B2B platforms, boundary resources lower the cost of dyadic governance but do not substitute for it, because decision rights over the assets and data that participation requires are located mainly with customers and partners.***

***P4. The more dispersed decision rights are, from the platform core to the customer boundary to the ecosystem, the more dyadic governance each expansion step requires.***

### *5.4. Endorsement in place of network effects*

Platform theory expects participation to become self-reinforcing through positive network effects, as additional participants increase the platform's value to others (Gregory et al., 2021; Rochet and Tirole, 2003). Digital infrastructures likewise scale through mechanisms that reinforce adoption (Henfridsson and Bygstad, 2013). The small, specialized user bases of B2B platforms weaken these dynamics (Anderson et al., 2022; Ritala and Jovanovic, 2024). In our cases, cooperation and platform participation spread with less-than-proportional effort through one main route: endorsement. Partners promoted co-developed solutions to their own clients, and evidence from earlier customers and markets helped persuade the next. Thus, where network effects are weak, endorsement – and related legitimacy of the platform’s value proposition (Thomas and Ritala, 2022) – is one useful mechanism by which relational components scale. Endorsement runs through participants' choices, not the orchestrator's design, which is consistent with the mediating role of trust and commitment between technical design and market adoption (Randhawa and Springer, 2025).

***P5. Where network effects are weak, the relational components of expansion scale mainly through endorsement by participants who already cooperate.***

## 6. Discussion

We asked how platform orchestrators in cyber-physical B2B ecosystems address the bottlenecks that impede the conversion of scalability into scaling. Our findings show that orchestrators address them by pairing two kinds of responses. Architectural responses make the technical side of an offering reusable across product lines, customers, and markets. Relational responses secure the cooperation of each business unit, customer, and partner whose decision the next expansion step requires. The two do not scale in the same way. Architectural arrangements accumulate as the platform expands, whereas cooperation must be secured anew with each new party, except where participants who already cooperate carry the offering to others. Scalability without scaling is the result: the architecture has resolved the technical bottlenecks, while the relational ones remain. This answer contributes to research on organizational scaling, replication, and B2B platform governance.

### *6.1. Theoretical contributions*

First, we contribute to research on organizational scaling by explaining how a platform can be scalable without scaling. Scalability research distinguishes scalability, a capability rooted in coherence among technological architecture, organizational architecture, and business model, from scaling, the process of expanding outputs without a proportional increase in inputs (Coviello et al., 2024). It explains stalled scaling through misalignment among resource, business model, and organizational scalability, in which growth along one dimension is held back by another (Jansen and Tippmann, 2026). Our findings show that in cyber-physical B2B platforms, the constraining dimension shifts in a particular direction. As architectural responses resolve technical bottlenecks, the bottlenecks to further expansion migrate to relational components held by business units, customers, and partners largely outside the orchestrator's authority (P1). The coherence that scalability research locates within the scaling organization can thus be achieved, even as scaling still depends on decisions the organization does not control. More importantly, the orchestrator's success drives this migration: the better the core serves new settings, the sooner expansion becomes limited by others' decisions. This specifies the recursive relationship between scaling and scalability (Jansen and Tippmann, 2026). Architectural scaling efforts strengthen the platform's scalability, but they also shift the constraint mainly beyond the orchestrator's reach. Our findings also extend ecosystem bottleneck research, which shows that firms gain by targeting the components that constrain a system and by moving as constraints shift (Adner and Kapoor, 2010; Hannah and Eisenhardt, 2018). This research has demonstrated how different firms can enter or improve such components. In B2B platform settings, however, a priority, a permission, or a commitment can be secured only from its holder, and then again from the next. Scalability without scaling is therefore not necessarily a failure of platform design but a stage that can follow from its success.

Second, we contribute to research on replication by showing what can and cannot be replicated when the setting that receives a template is held by an autonomous party. Replication research explains scaling as the transfer of a validated template. The replicator must identify which attributes to copy and balance them against adaptation to the new setting (Ringov et al., 2025; Winter and Szulanski, 2001). This view largely assumes that the replicator can implement the template at the receiving site, whether through ownership or a franchise contract. In cyber-physical B2B platforms, the receiving site is a business unit, a customer's operation, or a dealer's market, each with its own decision rights. Our findings show that the template then splits. Its technical side, consisting of data models, interfaces, deployment options, and channel support systems, can be copied exactly. Its relational side, the fit with each actor's assets, processes, and incentives, is relation-specific (Dyer and Singh, 1998) and must be rebuilt in each setting (P2). Orchestrators extended what could be replicated by codifying the terms of participation into boundary resources such as standard contracts, deployment menus, and tiered dealer programs. Codification, however, stopped at each party's decision to take part (P3). The relational side could nonetheless spread with less than proportional effort through endorsement, when customers and partners who already cooperated carried the offering to others (P5). Replication in meta-organizations therefore follows two routes: the orchestrator replicates arrangements, whereas cooperation is replicated, if at all, by those who already hold it. This shifts the replication question from how faithfully a template is copied to who carries each of its parts into the next setting.

Third, we contribute to research on B2B platform governance by showing that in cyber-physical B2B platforms, dyadic governance is a condition of participation rather than an exception to arm's-length governance (P3, P4). Platform governance research explains how owners govern many complementors at arm's length through boundary resources (Eaton et al., 2015; Ghazawneh and Henfridsson, 2013). In this view, partnerships typically start at arm's length and move to dyadic governance only where exceptional value can be co-created (Huber et al., 2017). In our cases, customers and partners took part only after dyadic work, such as personal contact, lead-customer development, and negotiated arrangements. Boundary resources lowered the cost of each dyad without replacing it. Boundary resources and relational governance thus act as complements rather than alternatives (Poppo and Zenger, 2002). The reason lies in the alignment that ecosystems require (Adner, 2017). Architecture makes the technical side of a complementarity generic, but alignment with each customer and partner remains specific, so it must be governed dyad by dyad. This also explains why trust and commitment mediate between technical design and market adoption (Randhawa and Springer, 2025): they must be built relationship by relationship. Moreover, the need for dyadic governance grows as decision rights over assets and data become more dispersed, from the platform core to the customer boundary and the ecosystem (Springer et al., 2025). This extends B2B platform governance from how control and decision rights are allocated to how orchestrators govern expansion when the rights that matter rest with others. It also clarifies why reconciling servitization and platformization as growth logics is difficult (Salonen et al., 2026): the platform makes the technical delivery of a service repeatable, but the service relationship on which its use depends remains bilateral.

### 6.2. Managerial implications

For managers, our findings suggest tracking where scaling bottlenecks are located before committing further platform investment. When planning to expand a platform, such as by connecting new customers, extending offerings to additional product families, or entering new markets through dealers, we suggest that managers identify the bottlenecks that constrain expansion and determine who has the authority to address them. This may involve the platform orchestrator, an internal business unit, a customer, or a dealer.

We also suggest that managers avoid what we call locus-mismatch: directing effort at a different locus from the one where the bottleneck is located. Outward mismatch occurs when firms keep investing in the platform core while expansion waits on customers' permissions or partners' priorities, as when Alpha's shared APIs waited on complementors' roadmaps. Inward mismatch occurs when firms bring in customers and partners before the core supports reuse, so that each new connection becomes a separate project, as Beta's customer-specific development work showed. Because bottlenecks migrate as the architecture matures (P1), this diagnosis must be repeated at each expansion step.

Platform scaling budgets should also separate built assets, such as backbones, interfaces, and support systems, from earned relationships, which require continuing resources with each new counterpart, including the firm's own staff. At Delta, for instance, the dedicated sales roles were set up once, whereas the monthly coaching of salespeople had to continue. Similarly, Gamma's distributor contracts were standardized once, whereas each distributor's agreement still had to be secured individually. Managers can track which locus holds the bottleneck with simple indicators: engineering changes per new product or market at the core, approval times per customer at the boundary, and selling effort per dealer in the ecosystem.

Finally, an installed base is not an adoption base. Because cooperation often spreads through endorsement, managers should prioritize collaborating with lead customers and partners willing to promote the offering to others and keep platform offerings visible in core industry communities and forums.

### 6.3. Limitations and future research

This study has limitations that point to further research. First, all interview evidence comes from the orchestrating firms, so customers, dealers, and complementors appear as the orchestrator sees them. Accounts of customer reluctance or partner readiness may therefore reflect the provider's priorities rather than the counterpart's assessment of value, risk, or control. Our account also follows expansion down a channel from the orchestrator rather than across parties that interoperate on equal terms. Multi-actor designs that follow the same deployment or partnership from both sides could reveal whether an apparent readiness problem is instead a rational rejection of the offering or of its governance terms. Second, five cases and 21 interviews support theory elaboration, not claims about prevalence or performance (Eisenhardt, 1989; Gioia et al., 2013). Larger samples could test our propositions and the diagnostic value of locus-mismatch, for example by examining whether architectural maturity shifts bottlenecks toward customers and partners, or whether endorsement predicts adoption where network effects are weak. Third, our accounts are retrospective and largely cross-sectional, so the migration of bottlenecks is inferred rather than observed. Moreover, none of our cases showed orchestrators, customers, and partners opening their systems and data to one another in step. Informants linked this to the risk of exposing data and operations to parties that are also competitors. Longitudinal studies could trace how bottlenecks move as platforms progress from launch to commercial scaling, and whether reciprocal opening and synchronized ecosystem development emerge over time. Fourth, our setting of asset-intensive industrial manufacturing limits transferability to software-intensive ecosystems and to consortium-led platforms in which several firms share orchestration (Springer et al., 2025). Finally, future research could examine when relational work itself becomes reusable, for instance through trusted standards, shared routines, and reputation. Conversely, it would be useful to examine when architectural reuse and replication break down as new asset configurations and security requirements emerge.

## 7. Conclusion

Cyber-physical B2B platforms can become more capable without becoming easier to extend – a phenomenon we call *scalability without scaling.* Across five global industrial incumbents, recurring bottlenecks arose at the platform core, the customer boundary, and the ecosystem. We demonstrate how orchestrators addressed them by pairing architectural responses, which create arrangements designed for reuse, with relational responses, which secure the cooperation needed to use them. Architectural arrangements could often be carried over directly into the next setting, whereas relational cooperation generally must be rebuilt, unless participants who already cooperate carry it to others through endorsement. Thus, we show that while architecture resolves technical bottlenecks, expansion becomes limited by decisions held by business units, customers, and partners. Scaling an industrial platform therefore requires asking not only what can be reused, but also what must be agreed again, and by whom. Overall, our study contributes to the understanding of scalability and scaling in B2B platforms and opens an agenda for a variety of further study in these settings.

## CRediT authorship contribution statement

**Shayala Yesmin:** Writing – review & editing, Writing – original draft, Visualization, Validation, Methodology, Investigation, Formal analysis, Data curation, Conceptualization. **Marin Jovanovic:** Writing – review & editing, Writing – original draft, Visualization, Validation, Supervision, Methodology, Formal analysis, Data curation, Conceptualization. **Pia Hautamäki:** Writing – review & editing, Writing – original draft, Visualization, Validation, Supervision, Methodology, Investigation, Formal analysis, Data curation, Conceptualization. **Paavo Ritala:** Writing – review & editing, Writing – original draft, Visualization, Validation, Supervision, Methodology, Formal analysis, Data curation, Conceptualization.

## Funding

The research did not receive any specific grant from funding agencies in the public, commercial, or non-profit sectors.

## Declaration of competing interest

None.

## Acknowledgements

The authors would like to thank the senior managers from the participating case companies for their time, availability, and willingness to share their insights.

# Appendix A. Illustrative evidence for the data structure

**Table A.1**
Illustrative quotations for the first-order concepts.

| **Aggregate 1 Platform core: rigidity versus renewal 114 in-vivo codes** | | |
| --- | --- | --- |
| Second-order themes | Illustrative quotations on first-order concepts | Case company |
| Core entrenchment (Bottleneck) – 60 codes | *The system landscape is so complex. I guess that's the biggest limiting factor. The complex and disconnected system architecture, I would say, so that you don't have data available everywhere. These kinds of disconnected systems and so forth are at the moment still limiting quite a lot.* | *Operation Network Manager, Beta* |
| | *If you think about our hardware portfolio in drives, we have like many different models, some of which are older than others. The connectivity to those products is different and sometimes a bit limited.* | *Head of Digital Business, Delta* |
| | *Our company has been a very local business. Every market has been doing its own things […], they have a lot of authority in the company, and they can decide what they want to do, how they do things. So that has turned into a lot of different ways of doing similar things.* | *Business Development Manager, Alpha* |
| | *Usually, those reasons are within their silo; you need to get them to think about the bigger picture. And that is usually the biggest challenge, I think: to get people to let go of what they're comfortable with and what they know* | *Analyst, Digital Technology and Partnerships, Gamma* |
| | *Existing sales channels and all the people are more or less used to selling hardware; now getting them to sell digital services is a challenge from a competence point of view; it's a different kind of product. You need to be talking with the customers quite confidently about digital solutions and cyber security* | *Head of Digital Business, Delta* |
| | *What we do now is to connect all our assets into one and we need to have one single technological platform where we collect just all the information like a fabric environment or the cloud environment or data lake or data warehouse or whatever you want to call it.* | *Head of Digital Business, Beta* |
| | *If I could change it now, we would have invested more money in some features of the legacy products that we have, so that the data quality would be better in the future.* | *Offering Director, Service Offering, Alpha* |
| Core reconfiguration (Architectural response) – 41 codes | *Within our business, the platforms we operate on are very independent. My understanding is that we are very flexible in scaling. If we notice a feature is needed by another market or machine, we can essentially turn it on with almost one click.* | *Manager, Worldwide Forestry Product Support, Epsilon* |
| | *We are approaching this in a very, very agile and startup-spirited manner, we try to figure out what the minimal thing is that we can do that we can continue the growth, and then at the same time, trying to think, OK, how do we solve this?* | *Chief Architect, Gamma* |
| | *Different types of satellites are used for different types of communication, so you actually have better connectivity.* | *Head of Digital Business, Beta* |
| | *We try to be better at recognizing the success stories and the reasons behind those success stories in certain markets, and then trying to expand those elsewhere, being cleverer in understanding why something is working somewhere and then trying to replicate or repeat that somewhere else* | *Aftermarket and Digital Solutions Sales Manager, Epsilon* |
| Internal legitimation (Relational response) – 13 codes | *I think it's mostly about change management internally, and like talking about the solutions and how they are helping us and making us more efficient and maybe even making us more profitable, rather than getting rid of people* | *Head of Digital Business, Delta* |
| | *That was part of our incentive scheme. For salespeople, they all had it in their incentives to scale it. So they had a financial interest to succeed in it. We were very strongly following the sales performance of this.* | *Business Development Manager, Alpha* |
| | *We call it a shared research portfolio, but basically the R&D work that we do that we make sure that we all align on what we're doing at least and then see if there are potential synergies where we could work together more. Let's say if, If we build a tool that it could work in our platform as well as in their platform, so that we do that from the beginning already in the R&D phase.* | *Analyst, Digital Technology and Partnerships, Gamma* |

| **Aggregate 2 Customer boundary: openness versus control 112 in-vivo codes** | | |
| --- | --- | --- |
| Second-order themes | Illustrative quotations on first-order concepts | Case company |
| | *I suppose that the biggest problem is this kind of master data problem, where humans are expected to gather this information whenever there is a human included in this kind of data gathering, then of course there's going to be X amount of problems. If we don't have the information about what kind of equipment, for example, we have there, then it can be that we cannot find enough volume so that we could scale something up.* | *Development Manager, Alpha* |
| | *The lack of standardization, what it means in practice, is that you can never go on board and connect to something directly.* Same thing as the EU. | *Head of Digital Business, Beta* |
| Boundary rework (Bottleneck) – 58 codes | *There are also some customers that are bigger customers that still buy our service but also have their own departments that create similar types of services, where then they are a little bit more reluctant to share their data with us.* | *Analyst, Digital Technology and Partnerships, Gamma* |
| | *That when we go out into the world, there's a lot of CRM systems for resellers to use, and next year something else, and a business system, this and that, and then of course also from the parent company we have certain systems used for our products here on the forest machinery side. So, we have very much like tailor-made and purpose-built systems, so to speak.* | *Division Sales Manager, Europe, Epsilon* |
| | *They are not interested at all in talking with us about solutions, because they have it all. They just want our data, and then they'll continue with their optimization teams on their own data. We do have these customers that are so advanced that they just want us to funnel the data* | *Senior Manager, Global Digital Business Development, Delta* |
| | *We would use AI to do that where we had anomaly detection models. Nowadays we also have a large language model of course that helps our experts.* | *Analyst, Digital Technology and Partnerships, Gamma* |
| Interface translation (Architectural response) – 34 codes | *Earlier, our strategy was that if the customer doesn't pay, then we are not utilizing IoT. So, if you don't pay, then there are no capabilities. Now we have been changing that direction; we will anyway connect the equipment, and we are utilizing connectivity for our own purposes to be able to do our job better* | *Director, Digital Service Operation, Alpha* |
| | *We somehow simplify the sales and delivery process so that a customer orders it themselves from a digital store and then configures it by themselves without any assistance from the company, so make it more like a self-service type of sale and delivery* | *Head of Digital Business, Delta* |

(*continued on next page*)

**Table A.1** (*continued*)

| **Aggregate 2 Customer boundary: openness versus control 112 in-vivo codes** | | |
| --- | --- | --- |
| Customer qualification (Relational response) – 20 codes | *We added software to our products to reduce size and reduce the cost of the hardware, but we increased our digital service delivery. And we can sell it because they also understand it. So now there is a performance agreement behind the sales, behind this digital service* | *Vertical Lead, Delta* |
| | *It's unbelievably important to pick the most important customer segments and build something useful for those and not try to build something for everyone.* | *Offering Director, Service Offering, Alpha* |
| | *We have long-term relationships, and they are often personal relationships for the big customers; we give you good access you need to be really, really open about these things. And then through that you build trust. That's something you gain over the years: that they trust you. Of course, it's easy to lose the trust* | *Chief Architect, Gamma* |
| | *We are targeting customers who will be happier to collaborate with us and to co-develop with us the products that make sense. So it's kind of finding pockets in the market that will help us with scalability* | *Senior Manager, Global Digital Business Development, Delta* |
| | *We've developed our products so it's actually cheaper for the customer to buy the service from us than to do the maintenance themselves. That's thanks to the efficiency of our service operations, optimized service intervals, and how we monitor machine condition. With that monitoring, we can optimize service intervals* | *Digital Application Lead, Epsilon* |
| | *Maybe it's then about prioritization. So not pushing these solutions to those markets which we think are not ready yet. So just being really practical about it, when the solutions become more accepted and spread more widely, then it's likely that also those not frontrunner countries or areas will at some points have noticed that.* | *Business Development Manager, Alpha* |

| **Aggregate 3 Ecosystem: reach versus readiness 56 in-vivo codes** | | |
| --- | --- | --- |
| Second-order themes | Illustrative quotations on first-order concepts | Case company |
| Absorption shortfall (Bottleneck) – 31 codes | *The biggest issue is resistance to change. That's the first thing that comes to mind in everything. And I mean it starts right with the customers themselves, or their drivers for instance, aren't even ready to use the level of digitization that's already in the product, or even the assistive technology that's there.* | *Division Sales Manager, Europe, Epsilon* |
| | *You may agree to some extent to that company on the channel partner authorization protocol, but you don't have full control of it; you have full control of your own people, but you don't have any control over the hiring process of the channel partner* | *Global Sales Operation Manager, Beta* |
| | *Customer's willingness to pay or accept anything extra is very limited, and it's also very hard to justify the value. So how can we bring digital capabilities some added value there? So that might be a challenge to get customers to also accept* | *Director, Digital Service Operation, Alpha* |
| | *They are weighing in, OK. How much does it cost for me to make the changes to my existing setup* versus *what I'm getting out of the service? Trying to convince the customer of the service value, and sometimes it's enough, and sometimes it's not. So, the changes that need to be done are so costly that they are not willing to do it* | *Head of Digital Business, Delta* |
| | *The number of customers and customer companies is also quite limited, and in fact, the trend is decreasing rather than increasing. As for the number of customers, consolidation is happening in different markets at different speeds, but the number of customers is decreasing* | *Division Sales Manager, Europe, Epsilon* |
| Channel enablement (Architectural response) – 10 codes | *We create some kind of virtual network of people in the regions who can help with these more complex projects, as well as in neighboring countries. So we try to find this kind of pool of people who have competence, and they can help sell these kinds of more complex solutions.* | *Operation Network Manager, Beta* |
| | *As part of our dealer development, we have defined some phases of dealer development. The first phase really starts with things that we feel are necessary for any customer we are selling our machines to: an entry-level baseline that we think everybody should be receiving to get the proper customer experience* | *Aftermarket and Digital Solutions Sales Manager, Epsilon* |
| | *We have sales companies in every country, and then they are grouped into regions, like in Western Europe, you have the UK, France, Spain, and so forth. So every sales company has salespeople who are basically interacting with our end customers and channels* | *Head of Digital Business, Delta* |
| | *For our company there would be a common platform, and that's where everyone can coordinate, communicate, and involve themselves in co-creation* | *Chief Architect, Gamma* |
| Partner commitment (Relational response) – 15 codes | *We had supplier A and now we are with supplier B, and supplier B allows us to have more flexibility on how our customers are using remote monitoring dashboards and therefore more scalable are better now with this second supplier. So, I do think that we have a lot of leverage in choosing which is the supplier that is feeding the most to scale the business to the priorities we have.* | *Senior Manager, Global Digital Business Development, Delta* |
| | *With the different companies, to try to find a common way to standardize things. That's the only thing and that's what we are doing. We are doing it a lot.* | *Head of Digital Business, Beta* |
| | *It is very much to understand the local needs, that we don't try to push something that the local industry and the local customers and dealers are not willing to do. Also it's very much about establishing the proper training programs, establishing a development process for the dealer that we agree with them, how they develop their capabilities step by step.* | *Aftermarket and Digital Solutions Sales Manager, Epsilon* |
| | *Let's say platform partners, their job is to make more money, and our job is to use less money, so of course there is a clash of interest every now and then. But with a major cloud provider, for example, we are building new solutions together and developing solutions accordingly. There is a long collaboration contract, so neither of us wants to go south. We both want to be successful.* | *Development Manager, Alpha* |

## Data availability

The data that has been used is confidential.

**Shayala Yesmin** is a Doctoral Researcher at the Business School at LUT University, Finland. She holds a master's degree in Digital Marketing and Corporate Communication from the University of Jyväskylä. Her research interest lies in the broader areas of B2B digital platforms and digital transformation. Her current research focuses on the cyber-physical platform ecosystem, B2B platform sales, and the integration of artificial intelligence in B2B platform settings.

**Dr. Marin Jovanovic** is an Associate Professor at the Department of Operations Management at Copenhagen Business School. He received a Ph.D. in industrial economics and management from KTH Royal Institute of Technology and a Ph.D. (cum laude) in industrial management from the Universidad Politécnica de Madrid. His research interests include digital transformation of manufacturing, maritime, and healthcare sectors, business-to-business platform ecosystems, and artificial intelligence. Marin serves as an editorial review board member for JPIM, JBR, and R&D Management. He has held positions at ESADE Business School and the University of Cambridge. Marin administers the blog about industry platforms research, https://www.industryplatforms.org/.

**Dr. Pia Hautamäki** is an Associate Professor of Industrial Sales in the Unit of Industrial Engineering and Management at Tampere University, Finland, and a Docent in B2B Digital Sales and Management at the University of Eastern Finland. She holds a D.Sc. (Econ. & Bus. Adm.) from the University of Vaasa, Finland. Her research examines business-to-business sales management, digital transformation, and environmental sustainability. Her work has been published in Industrial Marketing Management, Journal of Personal Selling & Sales Management, and Journal of International Marketing. Before joining academia, she spent nearly 20 years in B2B sales and sales leadership.

**Paavo Ritala** is a Professor of Strategy and Innovation at the Business School at LUT University, Finland. His research themes include ecosystems and platforms, the role of data, algorithms, and digital technologies in organizations, and the circular and regenerative economy. His research has been published in Journal of Management, Journal of Management Studies, Research Policy, Journal of Business Ethics, and Academy of Management Perspectives, among other outlets. He has received the Clarivate Highly Cited Researcher 2025 and 2026 award in the cross-field category. Prof. Ritala is the Co-Editor-in-Chief of R&D Management and serves on the editorial review boards of Journal of Product Innovation Management and Organization & Environment.